\pdfoutput=1
\documentclass[twocolumn]{aastex7}
\usepackage{amsmath}
\usepackage{graphicx}
\usepackage{gensymb}
\usepackage{booktabs}
\usepackage{CJK}
\usepackage[dvipsnames]{xcolor}
\graphicspath{{./figs/}{./}}

\newcommand{\herschel}{\textit{Herschel}}
\newcommand{\msun}{M_\odot}

\newcommand{\mb}{M_{\rm b}}
\newcommand{\ib}{i_{\rm b}}
\newcommand{\ob}{\omega_{\rm b}}
\newcommand{\Ob}{\Omega_{\rm b}}

\newcommand{\rin}{R_{\rm in}}
\newcommand{\rout}{R_{\rm out}}
\newcommand{\rdisk}{R_{\rm disk}}
\newcommand{\sigdisk}{\sigma_{\rm disk}}
\newcommand{\Odisk}{\Omega_{\rm disk}}
\newcommand{\idisk}{i_{\rm disk}}

\defcitealias{liu2026tess}{Liu26}
\defcitealias{xiao2023masses}{Xiao23}
\defcitealias{xiao2026transiting}{Xiao26}
\defcitealias{marshall2021search}{Marshall21}
\defcitealias{marshall2026systematic}{Marshall26}

\begin{document}
\begin{CJK*}{UTF8}{gbsn}
\title{Three-dimensional Architecture of a Candidate Solar System Analog}

\author[0009-0007-9015-9451]{Qingru Hu (胡清茹)}
\affiliation{Department of Astronomy, Tsinghua University, Beijing 100084, China}
\email{huqr24@mails.tsinghua.edu.cn}

\author[0009-0007-6412-0545]{Quanyi Liu (刘权毅)}
\affiliation{Department of Astronomy, Tsinghua University, Beijing 100084, China}
\email{liu-qy24@mails.tsinghua.edu.cn}

\author[0000-0003-4027-4711]{Wei Zhu (祝伟)}
\affiliation{Department of Astronomy, Tsinghua University, Beijing 100084, China}
\email{weizhu@tsinghua.edu.cn}

\author[0000-0003-1698-9696]{Bin Ren (任彬)}
\affiliation{Department of Astronomy, Xiamen University, Xiamen, Fujian 361005, China}
\email{rbb@xmu.edu.cn}

\correspondingauthor{Qingru Hu, Wei Zhu}
\email{huqr24@mails.tsinghua.edu.cn,weizhu@tsinghua.edu.cn}

\begin{abstract}
HD 50554 is a Sun-like star hosting two close-in transiting small planets, a cold gas giant, and a resolved debris disk, making it a rare candidate Solar System analog. We revisit its age and three-dimensional architecture using updated stellar parameters, Gaia DR4 epoch astrometry, archival radial velocities, and Herschel $70\,\mu\mathrm{m}$ imaging. Isochrone fitting and the [Y/Mg] chemical clock yield consistent ages of $3.1^{+0.6}_{-0.5}$ and $3.6\pm1.3$ Gyr, respectively, confirming that HD 50554 is closer to Solar age than some previous studies suggested. Our joint radial-velocity--astrometric fit gives an orbital inclination of $86.7^\circ\pm3.7^\circ$ for the cold giant, while disk modeling yields $i_{\rm disk}=90^\circ\pm17^\circ$. These results do not support earlier claims of large mutual inclinations; instead, the inner planets, cold giant, and debris disk are all consistent with a nearly coplanar configuration. The known giant is too far from the disk's inner edge to sculpt it, raising the possibility of an undetected Neptune-like planet in the outer system. HD 50554 thus provides a valuable benchmark for studying the formation and evolution of Solar-System-like architectures.

\end{abstract}


\section{Introduction}

The Solar System is pretty flat, with small mutual inclinations among the inner terrestrial planet, the outer gas and ice giants, and the cold classical Kuiper belt.
With the detection of over six thousand exoplanets, it is still unclear whether the coplanarity of the Solar System is a common feature of planetary systems or a rare coincidence (see reviews by \citealt{winnfabrycky2015, zhudong2021}). While the previous studies have been mostly limited to the close-in planets \citep[e.g.,][]{TremaineDong2012, Fabrycky2014, Zhu2018}, 
advances in high-precision astrometry with the Gaia mission \citep{2016gaia} and spatially resolved imaging at optical \citep[e.g., HST;][]{2014schneider}, infrared (e.g., Herschel; \citealt{2014greaves}), and millimeter wavelengths (e.g., ALMA; \citealt{Matra2025}) have enabled us to constrain the three-dimensional (3D) architecture of planetary systems at a much wider orbital range \citep[e.g.,][]{xiao2026transiting,zhang2026exoplanets}.

\begin{figure*}
    \centering
    \includegraphics[width=\linewidth]{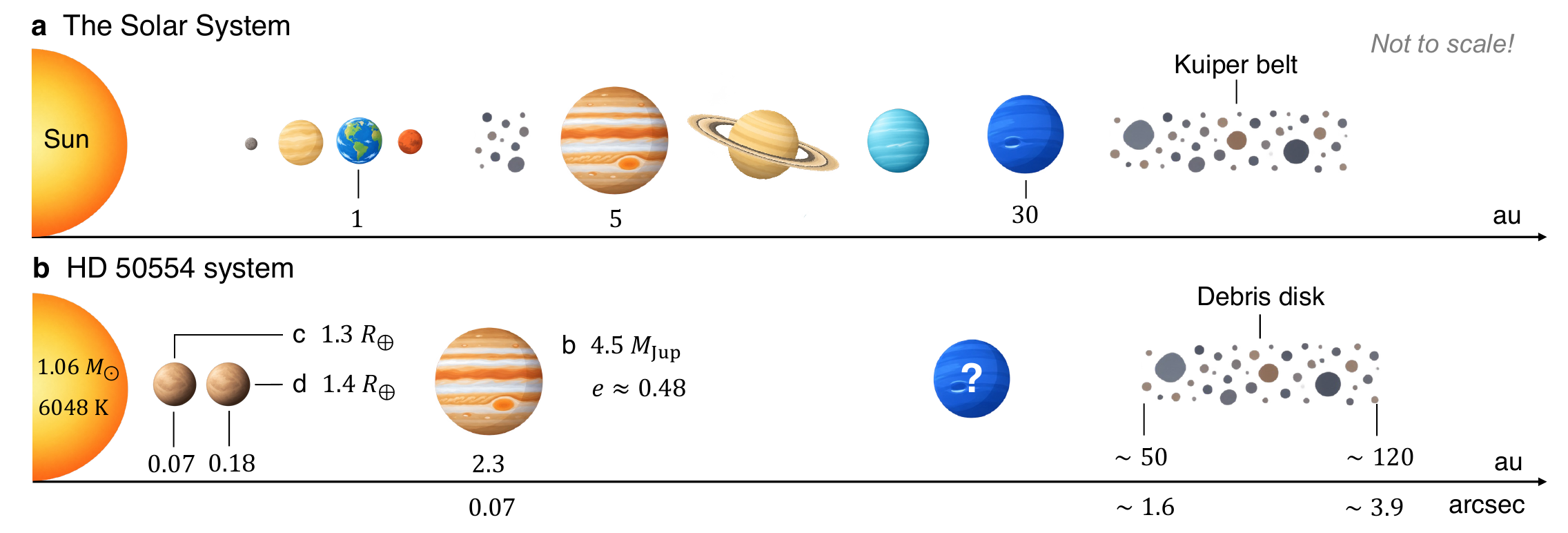}
    \caption{Illustrative schematic showing the basic properties of the HD 50554 system, and its similarity to our own Solar System.
    The stellar parameters are from Table~\ref{tab:stellar-param}, the parameters of planets c and d are from \citetalias{liu2026tess}, and the parameters of planet b are from our joint RV and astrometric fit (Table~\ref{tab:planet-params}).
    The debris disk parameters are based on the SED and imaging constraints in Section~\ref{sec:disk}.}
    \label{fig:cartoon}
\end{figure*}

With a Sun-like host star, a detected cold Jupiter \citep{fischer2002planetary, perrier2003elodie}, two validated close-in Earth-sized planets \citep[][hereafter \citetalias{liu2026tess}]{liu2026tess}, and a spatially resolved cold debris disk \citep{marshall2021search}, the planetary system around HD 50554 system is one of the few extra-solar systems that resemble many key aspects of the Solar System 
(see Figure~\ref{fig:cartoon} for an illustration).
In the following, we briefly review the basic properties and previous studies of HD 50554 and identify the unresolved issues that motivate the present study.

The host star, HD 50554, is a bright ($G\approx6.7$) Sun-like star with a mass of $M_\star=1.04\pm0.05~\msun$ and a metallicity of $[{\rm Fe}/{\rm H}]=-0.02\pm0.06$ \citep{Rosenthal2021CLS}.
While HD 50554 is undoubtedly an Gyr-old star, its exact age remains somewhat controversial.
On one hand, the traditional isochrone analysis based on the effective temperature, the total luminosity, and the metallicity gave  $3.5\pm2.5$~Gyr \citep{ghezzi2010stellar}. This value, though with a large uncertainty, would make the star close to a Solar age, making the planetary system even more similar to the Solar System. On the other hand, the lithium abundance and the rotational period constraints yielded a precise age of $2.16\pm0.29$~Gyr \citep{liu2014precisea}, pushing it away from the Solar value.
However, caution is warranted because the rotational period adopted in the latter study was derived from an empirical relation with chromospheric activity \citep{wright2004chromospheric}, and the lithium abundance may provide only weak age constraints for solar-type stars older than $\sim 1$~Gyr \citep{sestito2005time,weaver2024using}.
With the precise photometry and astrometry provided by Gaia and the newly developed chemical age methods, we are able to derive a more stringent age estimate.

Among the known planets in the HD 50554 system, planet b was the first to be confirmed by RV observations as a gas giant (minimum mass $M_{\rm b} \sin i_{\rm b}\approx 4.5 M_{\rm J}$) on a wide (orbital period $P_{\rm b}\approx 1230$~d) and moderately eccentric ($e_{\rm b}\approx 0.48$) orbit \citep{perrier2003elodie,fischer2002planetary}.
Recently, \citetalias{liu2026tess} validated HD 50554 c and d, which were two transiting planets originally found by the Transiting Exoplanet Survey Satellite \citep[TESS,][]{Ricker2014}.
Planets c and d have radii of $\approx1.3\,R_\oplus$ and $\approx1.4\,R_\oplus$, and orbit the star with periods of $\approx6.0$ and $\approx28.1$~d, respectively.
Although over 150 RV measurements have been collected for this bright target, neither of the two transiting planets is detected in the RV data, which places 95\% upper limits on their masses of $5.3\,M_\oplus$ and $10.4\,M_\oplus$, respectively.
Although no mass measurements yet, the small radii and short orbital periods place the two transiting planets below the known radius valley \citep{Fulton2017}, suggesting that they are likely rocky super-Earths rather than sub-Neptunes \citep{owen2017evaporation}.
 
Earlier studies have tried to constrain the inclination of the cold Jupiter by combining RV data with absolute astrometry from Hipparcos, the second and third Gaia data releases \citep[GDR2 and GDR3;][]{Gaia2018,gaia2023}. Specifically, a recent study derived an orbital inclination of $i_{\rm b}=111\pm6.5\degree$ and a true mass of $M_{\rm b}= 4.88_{-0.26}^{+0.31}~M_{\rm J}$ for planet b (\citealt{xiao2026transiting}, hereafter \citetalias{xiao2026transiting}; see also \citealt{xiao2023masses}).
Their finding indicates that the mutual inclination between the inner small planets and the outer gas giant is $\Delta i \gtrsim 21\degree$, a significant departure from coplanarity.
However, their measurement of $\ib$ is uncomfortably precise for the very limited information from astrometry. For a comparison, our independent analysis that combines RV, Gaia EDR3, and Hipparcos measurements through the \texttt{orvara} package \citep{brandt2021orvara} yields $\ib=100^{+20}_{-33}$$\degree$.
One possible reason for this discrepancy is that the analysis of \citealt{xiao2026transiting} neglects cross-release correlations between the GDR2 and GDR3 astrometric solutions, which share a substantial fraction of the underlying observations \citep[e.g.,][]{thompson2025revised}.
Moreover, we note that their solution for HD 50554 is driven mainly by proper motions from GDR2 and GDR3 and does not provide a good fit to the Hipparcos proper motion.
With the release of epoch astrometry data from Gaia DR4 \citep[GDR4,][]{gaiadr4}, we are now able to revisit the joint RV and astrometry analysis of HD 50554 b, which further constrain the 3D architecture of the system.

What makes the HD 50554 system even more interesting is the presence of a cold debris disk or exo-Kuiper belt outside the three known planets (Figure~\ref{fig:cartoon}). The majority of the observational studies about exo-Kuiper belts have been limited to the cold debris disks around stars that are relatively young ($<1$~Gyr; e.g., \citealt{Matra2025, Marino2026}). The presence of cold debris disk around a $>$Gyr-old Sun-like star is fairly uncommon. According to \citet{Bryden2006}, the fraction of Gyr-old Sun-like stars with disk IR flux ratio down to $L_{\rm IR}/L_\star\approx 4\times 10^{-5}$, which is the value of the HD 50554 disk \citep{DodsonRobinson2016}, is $\lesssim5\%$. The chance of having a cold giant planet around a Solar-like star with a Solar metallicity is at a comparable value \citep[e.g.,][]{Johnson2010, Wittenmyer2020}. Taking into account the fact that the presence of detected planet has not been found to correlate with the presence of debris disk \citep{Bryden2009, Yelverton2020}, one expects to have of order one Sun-like star within $30$~pc to host both cold giant and detectable exo-Kuiper belt. The HD 50554 system is therefore quite unique and probably the best match to the Solar System in this regard within its distance.

The debris disk in the HD 50554 system was revealed by a significant $70~\mu{\rm m}$ excess from Spitzer/MIPS \citep{beichman2005planets}.
The disk was later resolved in the $70~\mu{\rm m}$ \herschel\ PACS image \citep{DodsonRobinson2016}, which makes it possible to characterize the disk geometry and associate it with the inner planets \citep{pearce2022planet}.
In this way, \citet{marshall2021search} reported a disk inclination of $i_{\rm disk}=69_{-12}^{+4}$$\degree$, which deviates from edge-on by $\approx 21\degree$.
However, this result should be treated with caution because the lower and upper uncertainties of $i_{\rm disk}$ exhibit a large asymmetry, which suggests that the posterior of $i_{\rm disk}$ is highly non-Gaussian. This is confirmed with our independent analysis of the \herschel\ image, as will be revealed later.
HD 50554 was also observed as part of the Gemini Planet Imager (GPI) polarimetric imaging campaign \citep{Esposito2020}. Unfortunately, the debris disk was too faint to be detectable by GPI.

In this work, we carefully revisit the basic properties and three-dimensional architecture of the HD 50554 system. 
The paper is organized as follows: Section~\ref{sec:star} summarizes the stellar parameters and presents the updated isochrone age and chemical age measurements; Section~\ref{sec:cj} revisits the orbital orientation of planet b through a joint analysis of RV and astrometry and shows that its orbit is consistent with edge-on; Section~\ref{sec:disk} describes the properties of the cold debris disk, and the possibility of a hidden planet sculpting the disk's inner edge; Section~\ref{sec:summary} summarizes our results.

\begin{deluxetable}{lcc}
\tablewidth{\linewidth}
\tablecaption{Stellar parameters of HD 50554.\label{tab:stellar-param}}
\tablehead{
\colhead{Parameters} & \colhead{Values} & \colhead{Reference}
}
\startdata
TOI & 6965 & ... \\
HIP & 33212 & ... \\
GDR3 ID & 3380479015342121600 & GDR3 \\
RA\tablenotemark{a} &  06:54:42.78 & GDR3 \\
Dec.\tablenotemark{a} &  24:14:42.46  & GDR3 \\
$\mu_{\alpha^*}$~(mas yr$^{-1}$)& $-35.839 \pm 0.026$ & GDR3 \\
$\mu_{\delta}$~(mas yr$^{-1}$)& $-96.668 \pm 0.022$ & GDR3 \\
$\varpi$~(mas) & $32.223 \pm 0.024$ & GDR3 \\
$T_{\rm eff}$ (K)  & $6048\pm105$ & [1] \\
$\log g~(\log_{10}(\rm{cm}~\rm{s}^{-2}))$ & $4.17\pm0.12$ & [1] \\
$\mathrm{[Fe/H]}$ (dex)       & $-0.05\pm0.04$ & [1] \\
$v_\star\sin i_\star$~(km s$^{-1}$)       & $1.51\pm0.74$ & [1] \\
$R_\star~(R_\odot)$ & $1.08_{-0.03}^{+0.04}$ & [1] \\
$\mathrm{[Y/Mg]}$~(dex) & $0.04\pm0.05$ & [2] \\
$M_\star\,(\msun)$ & $1.06\pm0.05$ & This work \\
$\tau_{\rm iso}$~(Gyr) & $3.1_{-0.5}^{+0.6}$ & This work \\
$\tau_{\mathrm{[Y/Mg]}}$~(Gyr) & $3.6\pm1.3$ & This work \\
\enddata
\tablenotetext{a}{The reference time is J2016.0.}
\tablecomments{References: [1] \citet{freckelton2025gr8stars}; [2] \citet{casamiquela2020differential}.}
\end{deluxetable}

\begin{figure}
    \centering
    \includegraphics[width=\linewidth]{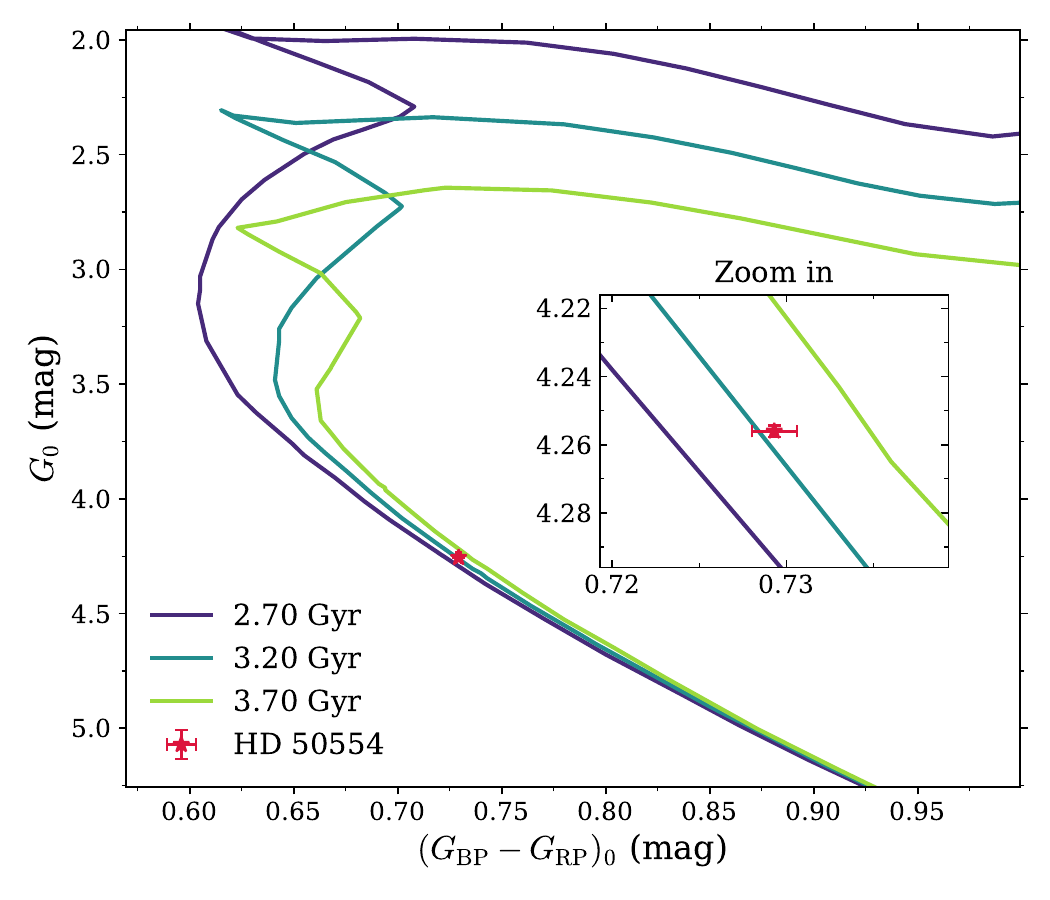}
    \caption{Theoretical isochrones of $2.7$, $3.2$ and $3.7$ Gyr and $[M/H]=-0.04$ in the absolute color-magnitude diagram. The red star with error bars represents HD 50554.}
    \label{fig:isochrone}
\end{figure}

\section{The Stellar Properties}\label{sec:star}

The stellar parameters of HD 50554 that we derive or adopt from literature studies are summarized in Table~\ref{tab:stellar-param}.
The astrometric parameters of HD 50554 are retrieved from GDR3\footnote{https://gea.esac.esa.int/archive/} \citep{gaia2023}. The parallax and distance of HD 50554 after parallax-zero-point correction is $\varpi=32.223\pm0.024$~mas and $d=31.033\pm0.023$~pc \citep{lindegren2021gaia,huang2021}. The extinction of HD 50554 is negligible due to its proximity, which is validated by the 3D dust map of \texttt{Bayestar19} implemented in \texttt{dustmaps}\footnote{https://github.com/gregreen/dustmaps} \citep{green2019}.
The absolute magnitude and intrinsic color of HD 50554 are $G_0=4.2560 \pm 0.0017$ and $(G_{\mathrm{BP}} - G_{\mathrm{RP}})_0=0.7293\pm 0.0013$, respectively.

For spectroscopic parameters of HD 50554, we adopt the latest measurement of effective temperature $T_{\rm eff}$, surface gravity $\log g$, metallicity $\mathrm{[Fe/H]}$, and projected rotational velocity $v_\star\sin i_\star$ from the \texttt{gr8stars} collaboration \citep{freckelton2025gr8stars}. We also include their stellar radius $R_\star$ measurement from spectral energy density (SED) fitting in Table~\ref{tab:stellar-param} for subsequent SED plotting (Section~\ref{sec:disk}).

Based on the accurate $G_0$ and $(G_{\mathrm{BP}} - G_{\mathrm{RP}})_0$ estimates from GDR3 and $\mathrm{[Fe/H]}$ from spectroscopic analysis in \citet{freckelton2025gr8stars}, 
we derive isochrone mass and age estimates for HD 50554 by matching the observed stellar parameters with theoretical isochrones, following a conventional Bayesian method developed in \citet{huang2022spectroscopy}. The theoretical isochrones are taken from PARSEC \citep{bressan2012parsec}, with $\mathrm{[M/H]}$ from $-0.12$ to $+0.06$~dex in steps of $0.01$~dex and age from $0.5$ to $5.5$~Gyr in steps of $0.05$~Gyr. The full grids include $813,026$ individual models.
Figure~\ref{fig:isochrone} compares HD 50554 to theoretical isochrones in the color-magnitude diagram.
The posterior distribution yields an isochrone mass of $M_\star=1.06\pm0.02~\msun$ and age of $\tau_{\rm iso}=3.1_{-0.5}^{+0.6}$~Gyr for HD 50554.
We reported an inflated $M_\star$ uncertainty of $0.05~\msun$ due to intrinsic systematic uncertainties in the isochrone analysis \citep[e.g.,][]{Tayar2022}.
Our isochrone age is consistent with the value of $3.5\pm2.5$~Gyr reported by \citet{ghezzi2010stellar}.
Our improvement in the age uncertainty can be attributed to high-precision parallax and thus high-precision absolute magnitudes achieved by GDR3.

In addition to the isochrone age, the ratios between $s$-process elements and $\alpha$-elements have been found to be chemical clocks for solar-metallicity stars over the last decade, among which the $\mathrm{[Y/Mg]}$-age relation is tight and applicable for both dwarf and giant stars \citep[e.g.,][]{nissen2020highprecision,chen2024kinematica}. 
\citet{casamiquela2020differential} used archive high resolution spectra from Ultraviolet and Visual Echelle Spectrograph (UVES) and High Accuracy Radial velocity Planet Searcher (HARPS) to derive chemical abundances of HD 50554, yielding $\mathrm{[Y/Mg]}=0.04\pm0.05$\footnote{https://cdsarc.cds.unistra.fr/ftp/J/A+A/635/A8/tablea3.dat}.
Based on the linear relation for age-$\mathrm{[Y/Mg]}$ from Equation~(6) in \citet{nissen2020highprecision}, the age inferred from $\mathrm{[Y/Mg]}$ for HD 50554 is $\tau_{\mathrm{[Y/Mg]}}=3.6\pm1.3$~Gyr. The uncertainty comes from the $1\sigma$ uncertainty of the linear relation and the measurement error of $\mathrm{[Y/Mg]}$.

In a short summary, HD 50554 is a Sun-like star with nearly Solar mass ($M_\star=1.06\pm0.05~\msun$), Solar metallicity ($\mathrm{[Fe/H]=-0.05\pm0.04}$), and close-to Solar age ($\tau_\star \sim 3-4$~Gyr).

\begin{deluxetable}{lc}
\tablewidth{0.5\linewidth}
\tablecaption{Fitted and derived parameters of our joint RV and astrometric model, which include the astrometric parameters of the barycenter of the HD 50554 system, and the orbital elements of the planet b' orbit.}
\label{tab:planet-params}
\tablehead{
\colhead{Parameter} & \colhead{This Work}}
\startdata
\multicolumn{2}{l}{\textit{Fitted parameters}} \\
\hline
$\Delta \alpha*~({\rm mas})$\tablenotemark{a} & $0.20\pm0.02$ \\
$\Delta \delta~({\rm mas})$\tablenotemark{a} & $0.18\pm0.02$ \\
$\mu_{\alpha*}~({\rm mas}~{\rm yr}^{-1})$ & $-35.80\pm0.01$ \\
$\mu_{\delta}~({\rm mas}~{\rm yr}^{-1})$ & $-96.81\pm0.01$ \\
$\varpi~({\rm mas})$ & $32.13\pm0.02$ \\
$P_{\rm b}~({\rm d})$ & $1222.8\pm1.3$ \\
$a_0~({\rm mas})$ & $0.30\pm0.01$ \\
$e_{\rm b}$ & $0.48_{-0.02}^{+0.01}$ \\
$\omega_\star~(^\circ)$\tablenotemark{b} & $184.0\pm1.7$ \\
$\ib~(^\circ)$ & $86.7\pm3.7$ \\
$\Ob~(^\circ)$ & $226\pm5$ \\
$T_{\rm p,b}-2450000$~(JD) & $5524\pm5$ \\
$\sigma_{\rm ast}~({\rm mas})$ & $0.04\pm0.01$ \\
\hline
\multicolumn{2}{l}{\textit{Derived parameters}} \\
\hline
$\mb~(M_{\rm J})$ & $4.54\pm0.18$ \\
$a_{\rm b}~(\text{au})$ & $2.29\pm0.04$ \\
\enddata
\tablenotetext{a}{The reference coordinate for HD 50554 is ($\alpha_{\rm ref}$, $\delta_{\rm ref}$)=($103.678251256481\degree$, $24.245087113121865\degree$) at reference time J2017.5.}
\tablenotetext{b}{The argument of periapsis of the planet is $\ob=\omega_\star+\pi$, while the other orbital elements of the planet are the same as the reflex orbit of the star.}
\end{deluxetable}

\begin{figure*}
    \centering
    \includegraphics[width=\linewidth]{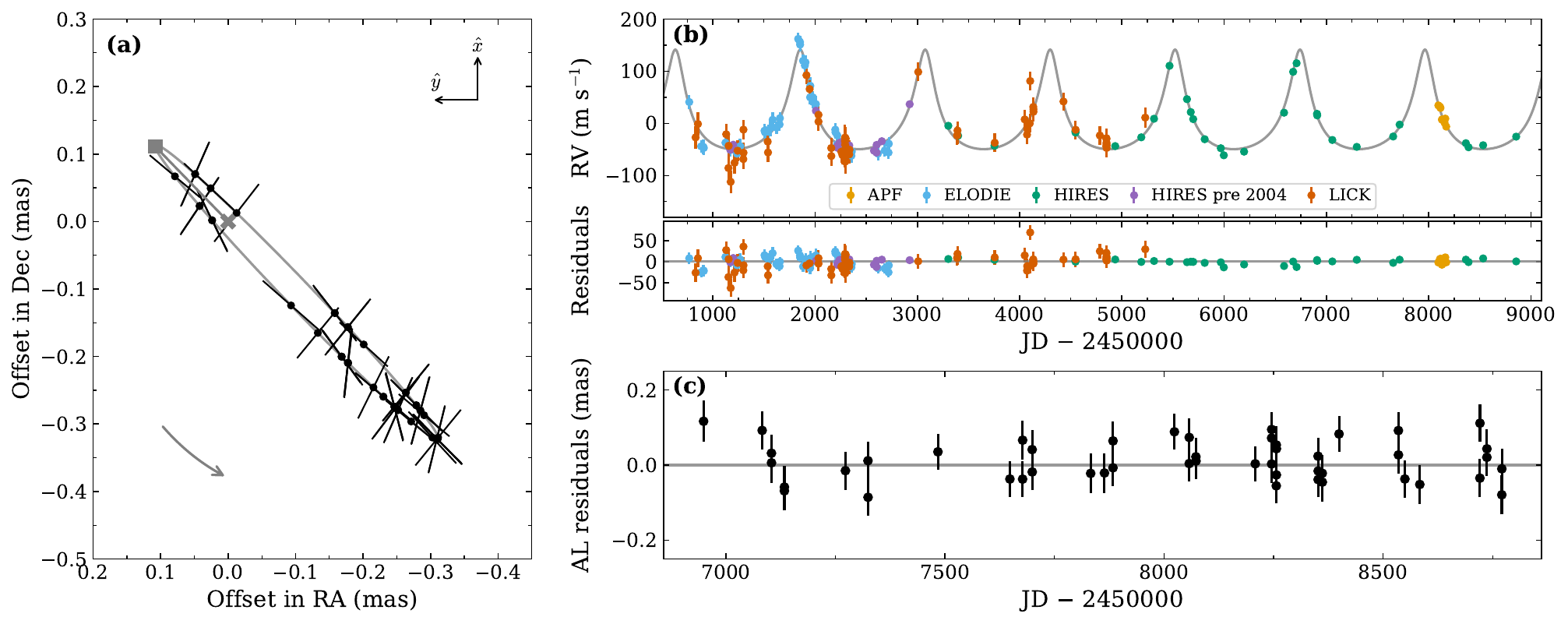}
    \caption{Joint RV and astrometric fit to HD 50554. Panel (a): Sky-projected stellar reflex orbit induced by HD 50554 b, shown as offsets in right ascension and declination after removal of the systemic proper motion and parallax. The gray curve shows the best-fitting orbit from the joint analysis. Black points mark the Gaia observation epochs, and the oriented black segments indicate the scan directions and 1-$\sigma$ along-scan (AL) uncertainties. The arrow denotes the direction of orbital motion with time. The gray cross and square show the system barycenter and the periapsis, respectively. Panel (b): Archival RV measurements used in the joint fit, including measurements from APF, ELODIE, HIRES, HIRES pre-2004, and LICK. The gray curve is the best-fitting RV model from the joint fit. The lower subpanel shows the corresponding residuals. Panel (c): Residuals of the Gaia AL astrometric measurements relative to the best-fit joint model.}
    \label{fig:gdr4}
\end{figure*}

\begin{figure}
    \centering
    \includegraphics[width=\linewidth]{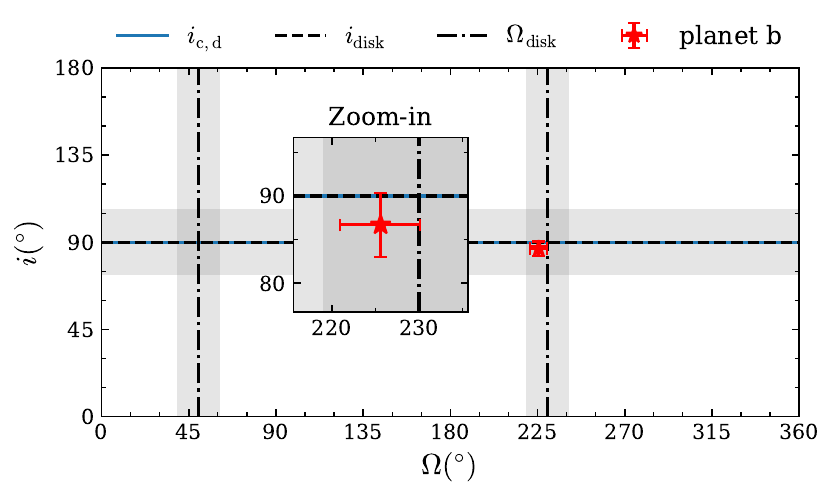}
    \caption{Constraints on the inclination, $i$, and longitude of ascending node, $\Omega$, for the HD 50554 planets and debris disk. The blue solid line marks the measured inclinations of the close-in transiting planets c and d, whose longitudes of ascending node are unconstrained. The black dashed horizontal line and dash-dotted vertical lines indicate the inclination and longitude of ascending node of the debris disk, respectively, with the gray shaded regions showing their 1-$\sigma$ uncertainties (Section~\ref{sec:disk}). Both disk-node solutions, separated by $180\degree$, are shown. The red point with 1-$\sigma$ error bars represents the orbital orientation of the gas giant planet b, whose inclination and node are determined from the joint RV--astrometric analysis. The inset zooms in on the region around planet b to facilitate comparison with the nearby disk solution.}
    \label{fig:architecture}
\end{figure}

\section{The Orbital Orientation of the Cold Gas Giant}\label{sec:cj}

GDR4 detects the astrometric motion of the cold gas giant and reports an inclination $\ib=81\pm5\degree$ and a longitude of ascending node $\Ob=39\pm6 \degree$ from the \texttt{OrbitalAlternative} solution that uses pure astrometric information \citep{gaiadr4_exoplanet}. This solution is already precise by itself, and it indicates a rather small mutual inclination than what \citetalias{xiao2026transiting} reported previously. We now provide a joint fit that combines Gaia epoch astrometry and the archival RV data to better constrain the 3D orbit of HD 50554 b.

We only include GDR4 along-scan measurements that are used in deriving the Astrometric Global Iterative Solution (AGIS) (\texttt{used\_by\_agis\_al=True}), which results in 421 per-CCD-transit measurements.
The measurements from individual CCDs during a single field-of-view (FOV) transit are binned by inverse-variance weighting.
This results in 48 per-FOV-transit along-scan measurements, which are used in the joint modeling.
We use archival RV data compiled in \citetalias{liu2026tess}, which includes observations spanning over 22~yr from Keck/HIRES, APF/Levy, Lick/Hamilton, and ELODIE.

We develop our own code \texttt{AstroMetRV} to do the joint modeling of Gaia epoch astrometry and RV data.
Our model adopts a right-handed coordinate system defined by the orthonormal triad [$\hat{\boldsymbol{x}},\hat{\boldsymbol{y}},\hat{\boldsymbol{z}}$], where $\hat{\boldsymbol{x}}$ points the direction of increasing declination (north), $\hat{\boldsymbol{y}}$ points the direction of increasing right ascension (east), and $\hat{\boldsymbol{z}}$ points towards the observer\footnote{The positive direction of our $z$-axis is opposite to the conventional positive direction of RV, which points away from the observer.}.
In the orbital plane, $\hat{\boldsymbol{x}}'$ points the direction of periapsis, $\hat{\boldsymbol{z}}'$ points the direction of the orbital angular momentum, and $\hat{\boldsymbol{y}}'$ points the direction defined by $\hat{\boldsymbol{z}}'\times \hat{\boldsymbol{x}}'$.
This convention differs from that of \citet{gaiadr4_exoplanet} in $\omega_\star$ and $\Ob$ by $180\degree$.
We only include the cold gas giant (planet b) in our joint astrometry and RV modeling, since the inner small planets (planet c and d) contribute negligibly to the astrometric signal and are undetected in the RV data \citepalias{liu2026tess}.
Additionally, we assume that the photocenter motion is equivalent to the stellar motion as the planet does not contribute light.
Our joint model has 12 primary fitted parameters: small offsets in Right Ascension and Declination ($\Delta \alpha^*,\Delta \delta$), proper motions ($\mu_{\alpha^*},\mu_{\delta}$), parallax ($\varpi$), orbital period ($P_{\rm b}$), the time of periapsis ($T_{\rm p, b}$), the angular semi-major axis of the photocenter orbit ($a_0$), the eccentricity ($e_{\rm b}$), the orbital inclination ($\ib$), the argument of periapsis of the star ($\omega_\star$), and the longitude of ascending node ($\Ob$).
Combined with the stellar mass measured from other methods, the semi-major axis of the planet relative to the host star ($a_{\rm b}$) and the mass of the planet ($M_{\rm b}$) can be derived.
We also include an astrometric jitter ($\sigma_{\rm ast}$), and RV offsets ($\gamma$) and jitters ($\sigma_{\rm RV}$) for each spectroscopic instrument.
The astrometric and RV jitters are added in quadrature to the along-scan and RV errors.

For RV model, the predicted RV is calculated as $\hat{v}=K\left[\cos(\nu+\omega_\star)+e\cos(\omega_\star)\right]$, where $K$ is the positive RV semi-amplitude, and $\nu$ is the true anomaly.
The RV likelihood is 
\begin{equation}
\begin{aligned}
    \mathcal{L}_{\rm RV} = \prod_{k=1}^{N_{\rm inst}} \prod_{j=1}^{N_{k}} \frac{1}{\sqrt{2\pi(\sigma_{j,k}^2+\sigma_{{\rm RV},k}^2)}} \cdot \\ \exp\left( -\frac{(v_{j,k}-\hat{v}_{j,k}-\gamma_k)^2}{2(\sigma_{j,k}^2+\sigma_{{\rm RV},k}^2)} \right),
    \end{aligned}
\end{equation}
where $N_{\rm inst}$ is the number of RV instruments, and $N_{k}$, $\gamma_k$ and $\sigma_{{\rm RV}, k}$ are the number of RV measurements, RV offset, and jitter term for the $k$-th instrument. $v_{j,k}$ and $\sigma_{j,k}$ the observed RV values and uncertainties.
The RV offsets are marginalized out as nuisance parameters following \citet{brandt2021orvara}.

For the Gaia epoch astrometry, the model for the along-scan abscissa $\hat{w}$ is synthesized by projecting the combined motion of the system's barycenter, the parallax motion, and the stellar reflex motion on to the 1D scan direction of Gaia.
The transformation of the stellar motion from the orbital plane to the celestial plane is done by the standard Thiele--Innes constants calculated from $\Ob$, $\ib$ and $\omega_\star$.
The likelihood for Gaia epoch astrometry is expressed as
\begin{equation}
\begin{aligned}
    \mathcal{L}_{\rm Gaia} = \prod_{j=1}^{N_{\rm Gaia}} \frac{1}{\sqrt{2\pi(\sigma_j^2+\sigma_{\rm ast}^2)}} 
    \exp\left(-\frac{(w_j - \hat{w}_j)^2}{2(\sigma_j^2+\sigma_{\rm ast}^2)} \right),
\end{aligned}
\end{equation}
where $N_{\rm Gaia}$ is the total number of Gaia astrometry measurements, and $\sigma_j$ is the measurement uncertainty of the 1D along-scan abscissa data $w_j$.

The total likelihood of the joint fit is $\mathcal{L}=\mathcal{L}_{\rm RV} \cdot \mathcal{L}_{\rm Gaia}$.
We impose a uniform prior $\mathcal{U}(0,2\pi)$ on $\ob$ and $\Ob$, and an isotropic prior on $\ib$.
The posterior is sampled using the Markov Chain Monte Carlo (MCMC) method as implemented in \texttt{emcee} \citep{2013PASP..125..306F} with 72 walkers for 4000 steps, and the first 1000 steps are discarded as burn-in.
Convergence was assessed by visually inspecting the chains, and we have checked that the chain length is greater than 50 times the auto-correlation length for each walker.
We sample the stellar mass from a Gaussian distribution with $\mathcal{N}(1.06\msun,0.05\msun)$ from Table~\ref{tab:stellar-param} to derive the semi-major axis $a_{\rm b}$ and planetary mass $M_{\rm b}$.
We adopt the posterior median as the best-fit value and quote the 16th-84th percentile credible interval as the $1\sigma$ uncertainty, summarized in Table~\ref{tab:planet-params}.
In Figure~\ref{fig:gdr4}, we show the orbital solution and the residuals of the RV and Gaia AL measurements.
The residuals are consistent with random Gaussian noise, which indicates that our model fits the data well.

Compared to the astrometry-only fit, the joint fit constrains the orbital parameters of planet b generally much better. This is because the RV data cover a much longer baseline and provide more constraining power. With the improved constraints on the orbital parameters, the orbital orientation of planet b is also revised, with now $\ib=86.7\pm3.7\degree$ and $\Ob=226\pm5\degree$,
\footnote{This is $46\pm5\degree$ in the convention of GDR4.}
respectively. The joint RV--astrometric fit thus pushes the orbit of planet b even closer to edge-on, in better agreement with the close-in transiting planets as well as the distant debris disk (Figure~\ref{fig:architecture}). 
The orbit of planet b is consistent with exact coplanarity with the debris disk. For planets c and d, although their longitudes of ascending node remain unknown, the lower bound on their mutual inclinations with planet b is consistent with 0 ($\Delta i=|90\degree-\ib|=3.3\pm3.7\degree$).

\section{The Debris Disk}\label{sec:disk}

\subsection{SED of the Star-disk System}

\begin{figure}
    \centering
    \includegraphics[width=\linewidth]{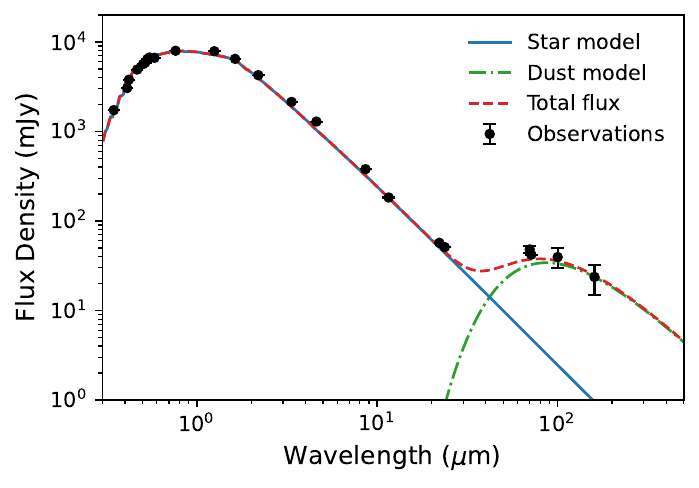}
    \caption{Spectral energy distribution of the HD 50554 star-disk system. The black points are the observed photometry. The blue, green and red lines show the star model, disk model and total flux, respectively.}
    \label{fig:sed}
\end{figure}

We first present the multi-band photometric data and a two-component SED model consisting of a PHOENIX stellar photosphere and a blackbody debris disk to give a general overview of the cold debris disk in the HD 50554 system.

Black points in Figure~\ref{fig:sed} show the observed broadband photometric measurements of HD 50554, covering ``Heritage" Stromgren and \textit{UBV} \citep{paunzen2015}, HIPPARCOS/Tycho-2 \citep{esa1997}, Gaia \citep{gaia2023}, 2MASS \citep{2masss2006}, WISE \citep{wise2010}, AKARI \citep{akari2010}, Spitzer \citep{chen2014ApJS}, and \herschel\ \citep{DodsonRobinson2016}.
The blue line demonstrates the photospheric spectrum of the host star using the PHOENIX/1D NewEra V3 stellar atmosphere grid \citep{Hauschildt2025} interpolated by stellar parameters described in Section~\ref{sec:star}.
We rebinned the high-resolution spectrum into logarithmically spaced wavelength bands ($\Delta \log_{10}\lambda~(\mu{m}) = 0.01$), computing the wavelength-averaged flux density in each band to facilitate comparison with broadband photometric data.
The infrared excess is clearly seen at \herschel\ bands of $70, 100$, and $160~\mu$m, which indicates the presence of a cold debris disk.
By adding a black-body disk model with an effective temperature of $T_{\rm BB}\approx59~\rm{K}$ \citep{DodsonRobinson2016} (the green dash-dot line), the total flux of the star-disk model can match the observations well (the red dashed line).
The blackbody radius corresponding to $T_{\rm BB}\approx59~\rm{K}$ is $R_{\rm BB}=(278~{\rm K}/T_{\rm BB})^2 (L_\star/L_\odot)^{1/2}~{\rm au}\approx 27$~au.

The black-body disk model with $T_{\rm BB}=59~\rm{K}$ predicts a flux density of $\sim 1.7~\rm{mJy}$ at $1.3~\rm{mm}$, which is detectable with ALMA at its Band 6 \citep[e.g.,][]{Matra2025}.
However, we caution that extrapolating a pure blackbody fit to millimeter wavelengths can overestimate the flux density of a cold debris disk, because dust grains emit inefficiently at wavelengths much larger than their sizes \citep[e.g.,][]{holland2017sons,sibthorpe2018analysis}. 
Besides, assuming a size distribution exponent of 3.5, \citet{marshall2026systematic} derived a total disk mass of $M_{\rm disk}=6.8_{-1.0}^{+1.7}~M_\oplus$, which is much larger than that of today's Kuiper Belt $M_{\rm KB}\sim 0.02-0.06~M_\oplus$ \citep{Pitjeva2022,Ruscio2020}.

\subsection{Debris Disk Geometry}\label{subsec:disk-arch}

\begin{deluxetable}{lcc}
\tablewidth{\textwidth}
\tablecaption{Parameters of the HD 50554 debris disk. \label{tab:disk-params}}
\tablehead{
\colhead{Parameter} & 
\colhead{\citet{marshall2021search}\tablenotemark{a}} & 
\colhead{This Work} }
\startdata
\hline
\multicolumn{3}{l}{\textit{Fixed}} \\
\hline
$f_\star~({\rm mJy})$ & 5.0 & 5.0 \\
\hline
\multicolumn{3}{l}{\textit{Derived}} \\
\hline
$f_{\rm disk}~({\rm mJy})$ & $38\pm1$ & $42.8\pm2.7$ \\
$R_{\rm in}~({\rm au})$ & $36.3_{-18.7}^{+17.5}$ & $41_{-28}^{+30}$ \\
$R_{\rm out}~({\rm au})$ & $113.7_{-17.4}^{+18.8}$ & $115_{-26}^{+29}$ \\
$\Omega_{\rm disk}~(^\circ)$ & $54.4\pm2.7$ & $50({\rm or}~230) \pm11$\\
$i_{\rm disk}~(^\circ)$ & $69.4_{-12.0}^{+3.9}$ & $90\pm17$\\
$\rdisk~({\rm au})$ & $75.0_{-5.7}^{+5.9}$ & $80_{-15}^{+13}$ \\
$\sigdisk~({\rm au})$ & $12.9_{-5.5}^{+5.9}$ & $12_{-8}^{+9}$\\
\enddata
\tablenotetext{a}{The FWHM disk width $\Delta R_{\rm disc}$ reported in \citet{marshall2021search} is converted to $\sigdisk$ using the relation $\Delta R_{\rm disc}=2\sqrt{2\ln 2}\sigdisk$. The $\rin$ and $\rout$ values are computed as $\rin=\rdisk-3\sigdisk$ and $\rout=\rdisk+3\sigdisk$, and the uncertainty is propagated accordingly.}
\end{deluxetable}

\begin{figure*}
    \centering
    \includegraphics[width=\linewidth]{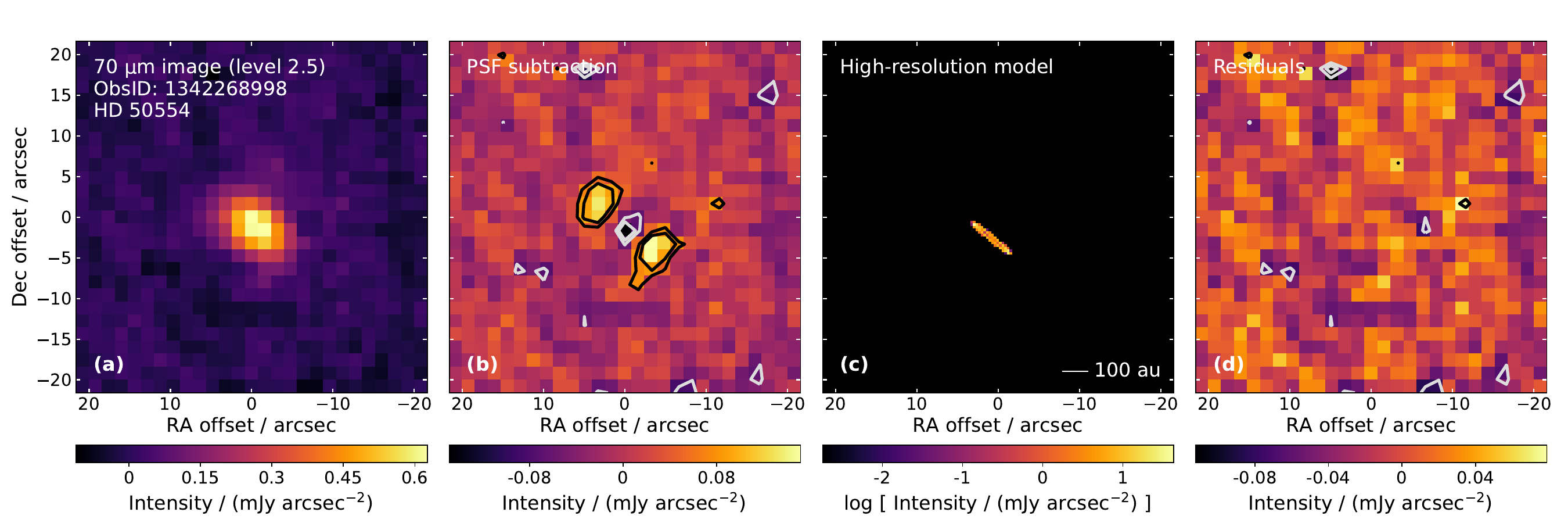}
    \caption{Modeling the resolved debris disk around HD 50554. From left to right: (a) the original \herschel/PACS $70~\mu$m image; (b) the image after subtraction of a PSF scaled to match the peak pixel intensity, revealing two lobes of residual emission that indicate the disk is spatially resolved; (c) the unconvolved, high-resolution image of the best-fit disk model; and (d) the residual image after subtraction of the best-fit model, with contours at $\pm2\sigma$ and $\pm3\sigma$. No significant residual structure remains at the disk location, indicating that the model adequately reproduces the observed emission.}
    \label{fig:diskimage}
\end{figure*}

In this section, we model the \herschel\ PACS $70~\mu$m image of HD 50554 to constrain the architecture of its debris disk, with particular interest on its inner edge $\rin$, outer edge $\rout$, inclination $\idisk$, and position angle $\Odisk$.

We download the level 2.5 PACS 70 $\mu$m image of HD 50554 from the \herschel\ Science Archive\footnote{\herschel\ Science Archive: \url{https://archives.esac.esa.int/hsa/whsa/}} (Observation ID: 1342268998).
The original image is shown in the left panel of Figure~\ref{fig:diskimage}.
We fit the image with a star plus an axisymmetric disk of a Gaussian radial surface brightness profile, using a code adapted from \citet{yelverton2019statistically}\footnote{\url{https://github.com/drgmk/pacs-model}}.
The star is treated as a point source at the center with a fixed flux of $f_\star=5.0$ mJy, interpolated from the PHOENIX stellar photosphere model (Figure~\ref{fig:sed}). 
The disk is assumed to be geometrically thin, given the weak constraining power of the low-resolution \herschel\ image on the disk scale height.
Our disk model has 7 free parameters: disk flux $f_{\rm disk}$, disk inner edge $\rin$, disk outer edge $\rout$, disk inclination $i_{\rm disk}$, disk position angle (or equivalently the disk longitude of ascending node) $\Odisk$, and a two-dimensional offset ($x_0,y_0$) to account for non-perfect \herschel\ pointing.
We define the inner and outer disk edges as the radii three standard deviations on either side of the peak of the Gaussian surface brightness profile. The mean radius and standard deviation of this profile are therefore $\rdisk\equiv(\rin+\rout)/2$ and $\sigdisk\equiv(\rout-\rin)/6$, respectively.
Because the \herschel\ image favors an edge-on disk, we set the disk inclination $\idisk$ to vary in the full range of $0-180\degree$. The position angle $\Odisk$ has a range of $0-360\degree$, measured from north to east. However, there exist two intrinsic degeneracies under $i_{\rm disk}\rightarrow 180\degree-i_{\rm disk}$ and $\Omega_{\rm disk}\rightarrow \Omega_{\rm disk}+180\degree$. The former is due to the unknown direction of dust motion in the disk, and the later is due to the unknown near side of the disk \citep{zhang2026exoplanets}.
As we will show later, the debris disk in HD 50554 is nearly edge-on, which mitigates the ambiguity on the two possible configuration of the disk plane.
The disk model is created at high resolution, rebinned to the PACS resolution, convolved with a point spread function calibrated on the star $\gamma$ Dra, and compared to the observed image.

The posterior distributions are sampled using the MCMC method \texttt{emcee} \citep{2013PASP..125..306F} with 200 walkers for 1,000 steps, and discard the first 500 steps as burn-in after convergence check. 
The median and $1\sigma$ uncertainties (68\% credible interval) of the disk parameters are shown in the right column of Table~\ref{tab:disk-params}, and corner plot of the posterior distributions are given in Appendix~\ref{app:corner}.
We also plot the original image, PSF-subtracted image, best-fit disk model, and residual image in Figure~\ref{fig:diskimage}.
The disk is nearly edge-on with $\idisk=90\pm17\degree$.
The posterior of $\Omega_{\rm disk}$ has two degenerate peaks separated by $180\degree$. Mapping the samples to $[0\degree,180\degree)$ yields $\Omega_{\rm disk}=50\pm11\degree$, with the equivalent solution at $230\pm11\degree$.
We also find that the posterior distributions of the disk outer edge and central location can be well constrained to $\rout=115_{-26}^{+29}$ au and $\rdisk=80_{-15}^{+13}$ au, but the distributions of the disk inner edge and standard deviation are broad, with $\rin=41_{-28}^{+30}$ au and $\sigdisk=12_{-8}^{+9}$ au.

Our modeling results of the debris disk are generally consistent with those from previous studies. Specifically, \citet{marshall2021search} characterized the HD 50554 debris disk by modeling the \herschel\ image with a similar approach but implemented in a different code\footnote{\url{https://github.com/jontymarshall/Trends_In_Spatially_Resolved_Discs}}.
As shown in Table~\ref{tab:disk-params}, their inferred parameters are generally consistent with our results within $1\sigma$ except for $f_{\rm disk}$ and $i_{\rm disk}$.
Our higher inferred disk flux may reflect methodological differences with \citet{marshall2021search}, and our corresponding star-plus-disk flux agrees more closely with the PACS photometry of \citet{DodsonRobinson2016}.
The difference in $\idisk$ is probably because they confined $\idisk$ to 0--$90\degree$, which would result in a half-Gaussian posterior for a nearly edge-on disk.

Our results of the debris disk modeling are also robust against the choice of surface brightness profiles. We have repeated the fits using alternative PSFs derived from observations of $\alpha$ Boo and $\alpha$ Tau, and obtained consistent disk parameters.
We have also replaced the Gaussian surface brightness profile with an $r^{-1.5}$ power-law profile, again finding consistent results.
This latter exercise is similar to that of \citet{pearce2022planet}, which also used the \citet{yelverton2019statistically} code and reported a disk inner and outer edge of $40\pm30$ and $140\pm50$ au for HD 50554, respectively.
One caveat remains that we do not explicitly model inter-pixel covariance, and spatial correlations may lead to underestimated uncertainties \citep[e.g.,][]{wolff2017hubble}.

To sum up, our modeling of the \herschel\ image places the debris disk at a characteristic radius of $\rdisk=80_{-15}^{+13}$ au, with an outer edge at $\rout=115_{-26}^{+29}$ au.
The inclination posterior peaks at $90\degree$, favoring a (nearly) edge-on orientation with $\idisk=90\pm17\degree$, and the position angle is well constrained to \mbox{$\Odisk=50~({\rm or}~230)\pm11\degree$}.
The disk orientation is consistent with that of the cold gas giant HD 50554 b (Section~\ref{sec:cj}) and the inner transiting planets, making the whole system therefore compatible with a coplanar configuration.
The nearly edge-on viewing geometry and the limited angular resolution of \herschel\ make the inner cavity difficult to resolve, leaving the disk's inner edge poorly constrained.

\begin{figure}
    \centering
    \includegraphics[width=\linewidth]{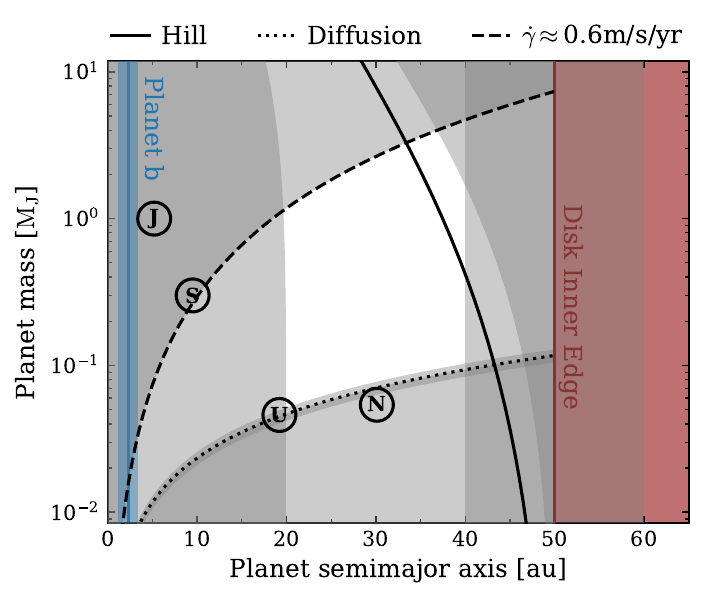}
    \caption{Dynamical constraints on the hidden planet sculpting the debris disk inner edge in HD 50554 system, based on the \texttt{SculptingPlanet} code from \citet{pearce2022planet}. The solid line shows the semi-major axis and mass of a planet that is 5 Hill radii away from the disk inner edge, which is estimated to be $50\pm10$ au as indicated by the red vertical line. The dotted line shows the minimum mass of a planet that can clear the material inside the disk inner edge within the system age, and the dashed line shows the maximally allowed RV linear trend of $\dot{\gamma}_{\rm max} \approx0.6~{\rm m}~{\rm s}^{-1}~{\rm yr}^{-1}$. The white region indicates the allowed parameter space for the hidden planet. The blue vertical line and shaded region show semi-major axis and periapsis to apoapsis distances of HD 50554 b. The locations of the Solar System's giant planets are marked by black circles for reference.}
    \label{fig:planet}
\end{figure}

\subsection{A Hidden Neptune-like Planet?}

Although not well constrained by \herschel, the disk inner radius can be estimated based on empirical relations. 
In the sample of spatially resolved debris disks from \citet{Esposito2020}, the inner radius of each disk exceeds its blackbody radius, in most cases by a factor of $\gtrsim 2$.
With the derived blackbody radius of $R_{\rm BB}\approx 27~{\rm au}$ for the HD 50554 debris disk \citep{DodsonRobinson2016}, it suggests that the actual inner edge of the disk should be $\gtrsim 50~{\rm au}$.
We therefore adopt an inner edge of the HD 50554 disk at $\sim50~{\rm au}$.

At $50~{\rm au}$, the Poynting--Robertson drag timescale is $\sim100$~Myr for $100\,\mu$m grains \citep{Wyatt1950}, and the collisional timescale is $\sim P/\tau\approx 9$~Myr, both much shorter than the system age of $\sim 3~{\rm Gyr}$.
Here $\tau$ is the optical depth of the debris disk, and we adopt $\tau\approx L_{\rm IR}/L_\star$.
Therefore, the debris disk in the HD 50554 system has to be continuously stirred to produce the small dust grains that we observe.
While the self-stirring by unknown massive bodies inside the disk always remains a possibility, the secular perturbation by the known cold giant,
HD 50554 b, at $a_{\rm b}\approx 2.3~{\rm au}$ with a moderate eccentricity $e_{\rm b}\approx0.48$, is capable of continuously stirring the debris disk, causing debris orbits to cross and initiating the collisional cascade, as shown in \citet{pearce2022planet}.
However, HD 50554 b is too far away from the disk inner edge ($\sim 50$ au) to truncate or sculpt it. This opens up an exciting possibility that an yet-undetected planet near the disk inner edge could be dynamically sculpting the debris disk, in a way similar to our Neptune sculpting the Kuiper Belt \citep{pearce2014dynamical}.
This theory has met with some success, with a new planet in the $\beta$ Pictoris system discovered at a location predicted by the sculpting mechanism \citep{sutlieff2026directa}.

Assuming a disk inner edge of $50~{\rm au}$, as argued before, and a reasonable uncertainty of $10~{\rm au}$, we can then predict the properties of the potentially hidden planet, and the allowed parameters are shown as the white region in Figure~\ref{fig:planet}. This figure is made using the \texttt{SculptingPlanet} code\footnote{https://github.com/TimDPearce/SculptingPlanet} that was developed by \citet{pearce2022planet}. 
If the disk edge is sculpted by a single planet, that planet should be separated from the disk inner edge by about 5 Hill radii, as indicated by the black solid curve in Figure~\ref{fig:planet}. The planet also needs to be massive enough to clear the material inside the disk inner edge within the system age, and this sets the minimum mass of the planet, as indicated by the dotted line. 
Along with the two dynamical constraints, we also plot in dashed line the maximally allowed RV linear trend of $\dot{\gamma}_{\rm max}\approx0.6~{\rm m}~{\rm s}^{-1}~{\rm yr}^{-1}$, which is constrained by RV measurements spanning over 22 years. The allowed parameters of the hidden planet responsible for sculpting the disk suggest that it should be a Neptune- to Jupiter-mass planet at a Neptune-like orbit.

\section{Summary}\label{sec:summary}

In this work, we have carefully characterized the three-dimensional architecture of the HD 50554 system, which hosts two known transiting planets (HD 50554 c and d) that are probably rocky, one gas giant (HD 50554 b) that are Jupiter-like, and a cold debris disk. Our main results are as follows.

\begin{itemize}

    \item \textit{Stellar parameters and age.} Using the updated GDR3 parallax and photometry, we refine the stellar mass and age of HD 50554 from isochrone fitting to be $M_\star=1.06\pm0.05~\msun$ and $\tau_{\rm iso}=3.1_{-0.5}^{+0.6}$~Gyr. Together with the $\mathrm{[Y/Mg]}$ chemical clock ($\tau_{\mathrm{[Y/Mg]}}=3.6\pm1.3$~Gyr), we find mutually consistent ages of $\sim3$--$4$~Gyr for this solar-type star. 

    \item \textit{Orbital configuration of the cold gas giant.} We perform a full orbital fit of HD 50554 b by combining the epoch astrometry from GDR4 and the archival RV data, obtaining $\ib=86.7\pm3.7\degree$ and $\Ob=226\pm5\degree$ (Table~\ref{tab:planet-params}). We find that the cold gas giant is consistent with a nearly edge-on orbit and coplanar with the debris disk.

    \item \textit{Geometry of the debris disk.} We model the \herschel\ PACS $70~\mu$m image of HD 50554 with a Gaussian-ring disk model, constraining $\rdisk=80_{-15}^{+13}$~au, $\rout=115_{-26}^{+29}$~au, \mbox{$\Odisk=50~({\rm or}~230)\pm11\degree$}, and $\idisk=90\pm17\degree$ (Table~\ref{tab:disk-params}). The disk inner edge may be sculpted by a yet unseen Neptune-like planet.

\end{itemize}

The main result of this work is that the HD 50554 system is consistent with a coplanar geometry across its four known components---the transiting planets c and d, the cold gas giant b, and the debris disk---reminiscent of the flat architecture of our own Solar System (Figure~\ref{fig:architecture}). Unlike Jupiter, the cold gas giant HD 50554 b has a highly eccentric orbit ($e=0.48$). No similarly massive companion has been detected, potentially as far out as the cold debris disk's outer edge, making planet--planet scattering unlikely \citep[e.g.,][]{lizhu2026}. The origin of planet b's high eccentricity remains unclear.

To our knowledge, HD 50554 is the only system discovered to date that simultaneously hosts inner small and likely rocky planets, a cold gas giant, and a resolved cold debris disk. Together with a Sun-like host, a flat architecture, and the possible presence of a hidden Neptune-like planet sculpting the disk inner edge, HD 50554 best matches the Solar System in many aspects and serves as a unique laboratory for understanding how planetary systems like our own form and evolve.

\begin{acknowledgments}
Work by Q.H.\ , Q.L.\ and W.Z.\ was supported by the National Natural Science Foundation of China (grant Nos.\ 12173021 and 12133005). We would like to thank Fei Dai for first pointing out the debris disk to us. We thank Huiling Chen, Yang Huang, Haochang Jiang, Doug Lin, Feng Long, Yanqin Wu, and Jiayue Zhang for useful discussions.
\end{acknowledgments}

\software{\texttt{numpy} \citep{harris2020array},
          \texttt{matplotlib} \citep{hunter2007matplotlib},
          \texttt{astropy} \citep{2022ApJ...935..167A},
          \texttt{emcee} \citep{2013PASP..125..306F}
}

\appendix

\section{Corner Plot of Disk Modeling}\label{app:corner}

\begin{figure*}
    \centering
    \includegraphics[width=\linewidth]{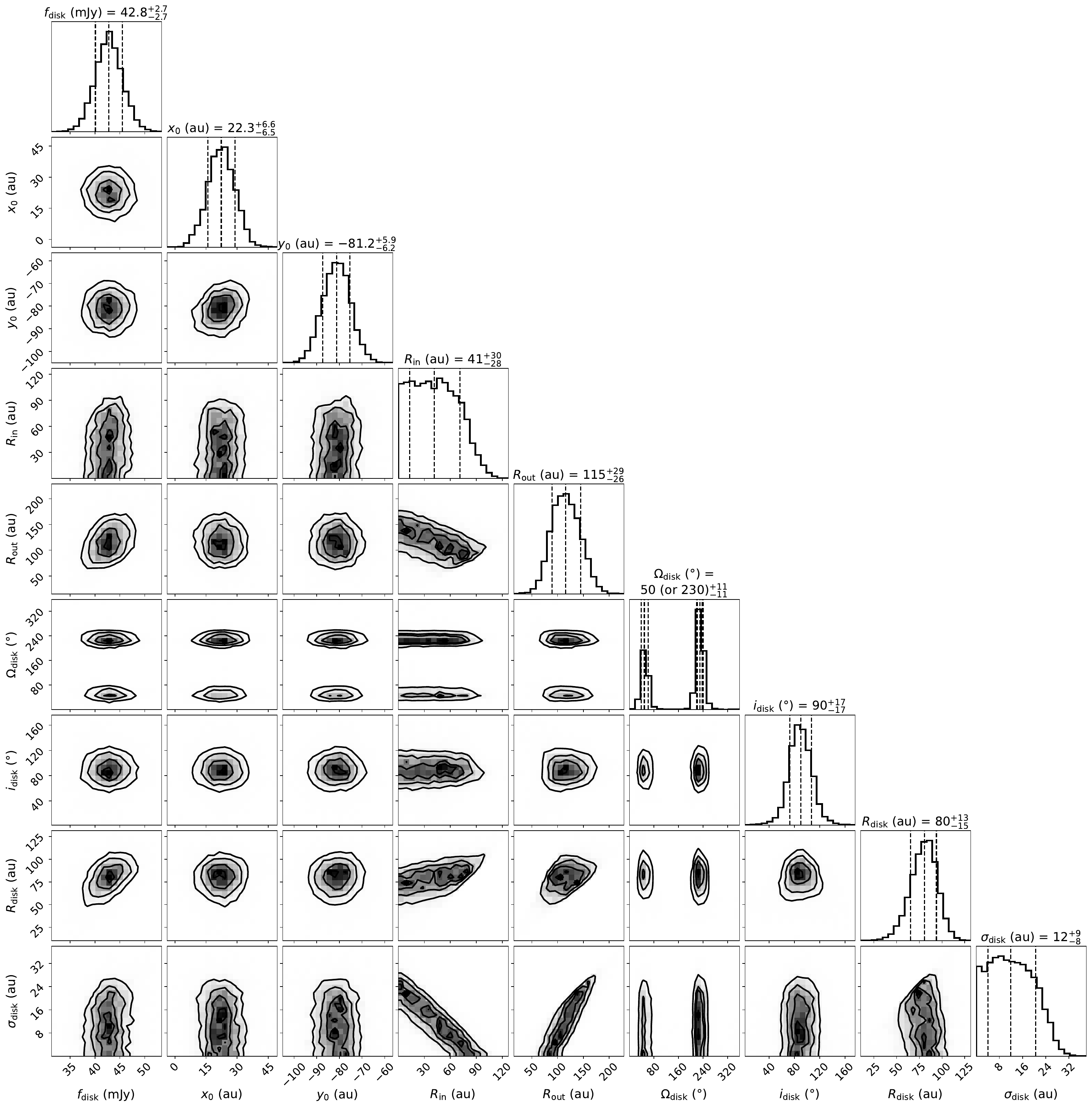}
    \caption{Corner plot from the \herschel\ $70~\mu \rm{m}$ image fitting of the debris disk in HD 50554.}
    \label{fig:diskcorner}
\end{figure*}

We present in Figure~\ref{fig:diskcorner} the corner plot of the posterior distributions of the disk parameters derived from modeling the \herschel\ $70~\mu$m image of HD 50554. The parameters are explained in Section~\ref{subsec:disk-arch}. The median and $1\sigma$ uncertainties of the parameters are summarized in the right column of Table~\ref{tab:disk-params}.

\clearpage
\bibliography{ref,arxiv}{}
\bibliographystyle{aasjournalv7}

\end{CJK*}
\end{document}